\documentclass[11pt]{article}
\usepackage[T1]{fontenc}
\usepackage{lmodern}
\usepackage[letterpaper,hmargin=1in,vmargin=0.9in]{geometry}
\usepackage{amsmath,amssymb,amsthm}
\usepackage{graphicx}
\usepackage{booktabs}
\usepackage[font=small,labelfont=bf]{caption}
\usepackage{microtype}
\usepackage{enumitem}
\setlist[itemize]{itemsep=2pt,parsep=0pt,topsep=4pt}
\usepackage[numbers,sort&compress]{natbib}
\usepackage[colorlinks=true,linkcolor=black,citecolor=black,urlcolor=black]{hyperref}

\newtheorem{lemma}{Lemma}
\newtheorem{proposition}{Proposition}

\DeclareMathOperator{\asinh}{asinh}
\DeclareMathOperator{\tr}{tr}
\DeclareMathOperator{\diag}{diag}
\newcommand{\ssim}{\mathrm{SSIM}}
\newcommand{\nw}[1]{\|#1\|_w}
\newcommand{\T}{\mathsf{T}}
\begin{document}

\begin{center}
  {\LARGE SSIM-Inspired Compander for Image Coding}\\[2.2ex]
  {\large Yuriy A. Reznik}\\[0.6ex]
  Massachusetts Institute of Technology, Cambridge, MA, USA\\
  \texttt{yreznik@mit.edu}
\end{center}
\vspace{0.5ex}

\begin{abstract}
\noindent
The design of a compander that makes a quantizer for squared error optimal for another
distortion measure is a known problem of quantization theory. We reduce it to practice for
image coding. The distortion measure is the SSIM index, and the quantizers are standard
image and video codecs that are optimized for PSNR. We show that SSIM meets the assumptions
of the theory. The theory gives a lower bound on the rate of any compander, and we prove
that no compander for SSIM reaches it. We design one with a small redundancy. Its
reconstruction filter recovers the image from the decoded picture alone, and its companding
filter is the inverse of the reconstruction filter, computed by iteration. The compander needs
no training, no side information and no changes to the codec. With HEVC, VVC and
JPEG~2000 encoders on the Kodak images at three resolutions, it reduces the rate at equal
SSIM by about 10\%, 9\% and 7\%, from the lowest to the highest resolution.
\end{abstract}

\section{Introduction}\label{sec:intro}

\begin{figure}[!ht]
  \centering
  \includegraphics{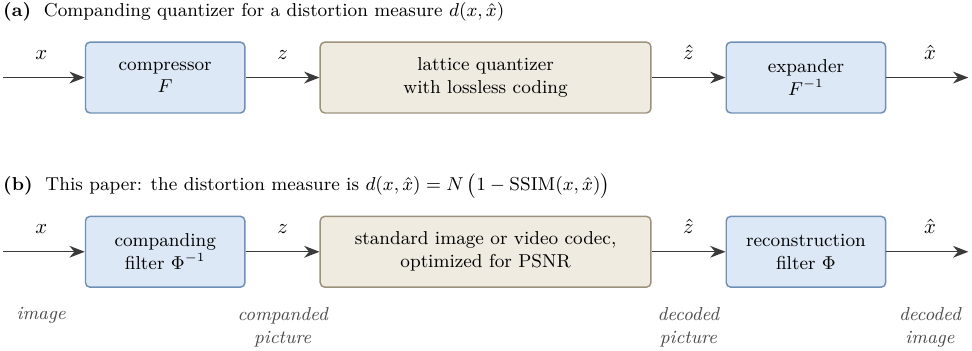}
  \caption{The companding quantizer and the system of this paper. The codec is not changed.}
  \label{fig:arch}
\end{figure}

Figure~\ref{fig:arch}(a) shows a companding quantizer: an invertible map~$F$, the compressor, is applied to the source vector~$x$. The result is
quantized by a lattice quantizer, and the indices of the quantizer are coded losslessly.
The decoder applies the inverse map~$F^{-1}$, the expander. The quantizer is designed for
squared error. The compressor and the expander, which together form a compander,
adapt it to a distortion measure $d(x,\hat x)$ that is not a function of the difference
$x-\hat x$. Linder, Zamir and Zeger analyzed this system for high
rates~\cite{linder1999}. They found its rate for any compressor, the condition that an
optimal compressor satisfies, and the redundancy of a compressor that does not satisfy it.

This paper reduces the theory to practice for image coding. Figure~\ref{fig:arch}(b) shows
our system. The source is an image. The distortion measure is the structural similarity
(SSIM) index~\cite{wang2004}. The quantizer with its lossless coder is a standard image or video
codec that is optimized for the peak signal-to-noise ratio (PSNR). The compressor and the
expander are two filters. We call them the companding filter and the reconstruction filter,
and we call the array between them the companded picture.

\emph{The codec as the quantizer.} Most classic image and video codecs were designed to
optimize the PSNR, which is a function of the mean squared error. The MPEG and JVET
committees evaluate their codecs by the PSNR~\cite{wpom2020,ohm2012,tan2016},
and the basic theory of lossy compression is built on squared
error~\cite{gray1998}. Such a codec is a practical quantizer for squared error.
Its rate lies above the theoretical bound, as the rate of the lattice quantizer
does~\cite{linder1999}.

\emph{SSIM as the distortion measure.} The final objective in image coding is to achieve
high mean opinion scores (MOS)~\cite{bt500}. Among the various metrics that correlate well
with MOS, SSIM is a particularly simple and popular one.

\emph{Contributions.} In its general form the problem is known~\cite{linder1999}. The
contributions of this paper belong to its reduction to practice.
\begin{itemize}
\item \emph{SSIM in the theory.} We show that SSIM meets the assumptions of the theory,
and we give its sensitivity matrix. It is known that the condition of the optimal
compressor need not have a solution~\cite{linder1999}. We prove that it has none for
SSIM.
\item \emph{A compander for SSIM.} We design a compander whose redundancy is about one
fifth of the redundancy of direct coding, in which the codec codes the image itself. The
reconstruction filter is given by explicit
formulas and uses the decoded picture alone. The companding filter is its inverse, computed
by an iteration that calls the reconstruction filter.
\item \emph{Implementation and tests.} We produce an open-source implementation of the
proposed design. The complexity of the reconstruction filter is 62 multiplications per
pixel. The companding filter repeats this computation 8 to 21 times, depending on a
tolerance that trades its running time against its accuracy. With HEVC, VVC and JPEG~2000 encoders on the Kodak images at
three resolutions, the compander reduces the rate at equal SSIM by about 10\%, 9\% and 7\%, from the lowest
to the highest resolution. At equal rate the average PSNR falls by 0.6 to 1.3~dB.
\end{itemize}

\emph{Related work.} Methods that adapt image and video coding to perceptual criteria fall
into three groups. The first builds a perceptual metric into the
codec~\cite{swang2012,swang2013} and is specific to that codec. The second applies a
pre-processing filter before an unmodified encoder to remove perceptually irrelevant
details~\cite{vanam2013,vidal2017,chadha2021}. A pre-processing filter for SSIM
was suggested in~\cite{reznik2023} and tried with an unsharp mask
in~\cite{trudeau2022}. None of these filters is reversed after decoding, so their changes
remain in the decoded image. The third group places a standard codec between two neural
networks trained through a differentiable model of the
codec~\cite{guleryuz2021,guleryuz2022,isik2023,guleryuz2026,khan2025,hu2024}.
The proposed compander has the same structure, but its filters are derived analytically
from the formula of SSIM. They require no training and no model of the codec. Unlike
pre-processing, it is reversible: without coding, its two filters
reproduce the image nearly losslessly, with a PSNR of 59 to 64~dB for 8-bit pictures. The
companding filter is a form of divisive normalization, which is known from models of
visual masking~\cite{watson1997}, perceptual image coding~\cite{malo2006} and quality
metrics~\cite{laparra2016}. In those works the transform is given and the quality measure
follows from it, whereas here the transform is derived from the quality measure.

\emph{Outline.} Section~\ref{sec:theory} states the known results, shows that SSIM meets their assumptions,
and proves that the condition of the optimal compressor has no solution for SSIM.
Section~\ref{sec:filters} derives the
compander. Section~\ref{sec:impl} describes its implementation, and
Section~\ref{sec:results} reports the tests. Section~\ref{sec:disc} discusses the
extensions of the compander and its limits.

\section{Companding for SSIM}\label{sec:theory}

\subsection{Known results}\label{sec:arch}

Let~$x$ denote the luma of an image, an array of~$N$ pixel values. The companding filter
maps the image~$x$ to an array~$z$ of the same size, which is the companded picture, or
the picture for short. The codec returns a decoded picture~$\hat z$, and the
reconstruction filter maps it to the decoded image~$\hat x$. We denote the map of the
reconstruction filter by~$\Phi$,
\begin{equation}\label{eq:phi}
  \hat x = \Phi(\hat z),
\end{equation}
and the companding filter is its inverse,
\begin{equation}\label{eq:phiinv}
  z = \Phi^{-1}(x).
\end{equation}
In the terms of~\cite{linder1999}, the map~$\Phi^{-1}$ is the compressor, and the map~$\Phi$ is the expander. Chroma planes pass unchanged, and for video every frame is filtered
by itself.

\emph{Assumptions.} Let $d(x,\hat x)$ denote the distortion measure. The theory makes three
assumptions about it.
\begin{itemize}
\item[a)] The distortion is three times continuously differentiable in the decoded image~$\hat x$, and its third derivatives are bounded.
\item[b)] The distortion is not negative, and it is zero only when the decoded image is the
original image.
\item[c)] The matrix of the second derivatives of the distortion with respect to the
decoded image, taken at $\hat x=x$, is positive definite and continuous in~$x$.
\end{itemize}
For a quality metric these assumptions have a plain meaning. The metric changes smoothly
with a small coding error, only the original image has the highest quality, and every small
error lowers the quality. Some measures of image quality are known to meet
them~\cite{linder1999}. The distortion of a small error $e=\hat x-x$ is then a quadratic
form,
\begin{equation}\label{eq:Lquad}
  d(x,x+e) \approx e^\T M(x)\,e ,
\end{equation}
where the matrix $M(x)$ is the matrix of assumption c) multiplied by $1/2$. It is called the
sensitivity matrix of the distortion measure.

\emph{Rate and redundancy.} Let~$A$ denote the Jacobian matrix of the reconstruction
filter~\eqref{eq:phi} at the picture~$z$. A coding error $\eta=\hat z-z$ of the picture
produces the error $e\approx A\eta$ of the image. By formula~\eqref{eq:Lquad}, its
distortion is approximately $\eta^\T\Gamma\,\eta$, where
\begin{equation}\label{eq:M}
  \Gamma = A^\T M\,A .
\end{equation}
We state the results for the lattice of a uniform quantizer of the picture with a small
step, with lossless coding of the quantization indices at their entropy. Let~$\bar d$ denote the expected distortion per pixel, and let $H(x)$ denote the
differential entropy of the image. At high rates the rate in bits per pixel
is~\cite[Theorem~1]{linder1999}
\begin{equation}\label{eq:RD}
  R(\bar d) = \frac{H(x)}{N}+\frac{\mathrm{E}[\log_2\det M]}{2N}-\frac12\log_2(12\,\bar d)+\Delta,
\end{equation}
where
\begin{equation}\label{eq:penalty}
  \Delta = \frac12\log_2\frac{\mathrm{E}[\tr\Gamma]}{N}-\frac{\mathrm{E}[\log_2\det\Gamma]}{2N},
\end{equation}
and the expectations are over the images of the source. The first three terms of
formula~\eqref{eq:RD} do not depend on the filters. The number~$\Delta$ is not negative,
and it is zero if and only if~\cite[Theorem~2]{linder1999}
\begin{equation}\label{eq:cond}
  A^\T M\,A = c\,I
\end{equation}
for every image, where~$I$ is the identity matrix and~$c$ is a constant. The squared error
of the picture is then the distortion, up to the constant~$c$, and an encoder that
minimizes the first minimizes the second. A compander that meets
condition~\eqref{eq:cond} is optimal. For any other compander the number~$\Delta$ is its
redundancy in bits per pixel, over an optimal compander or, when none exists, over the
lower bound on the rate. We call it the penalty of the compander. When the encoder codes
the image itself, the matrix~$A$ is the identity matrix, and the number~\eqref{eq:penalty}
is the penalty of direct coding.

Condition~\eqref{eq:cond} is a system of partial differential equations for the companding
filter, and it need not have a solution~\cite{linder1999}. It has one when the distortion
is a sum of terms that depend on single samples, or on single coefficients of an orthogonal
transform. For the other cases, the same paper gives the best compressor among the maps
that act on every sample separately, and its redundancy.

\subsection{SSIM as a distortion measure}

We use the basic form of the SSIM index, with one scale, the standard window and the standard
constants~\cite{wang2004}. Let~$w_k$ denote the weights of the SSIM window, where the index~$k$ is the offset from the
center of the window. The weights are positive and symmetric, and their sum is one. The
standard window is an $11\times11$ Gaussian with the standard deviation $\sigma_w=1.5$
pixels. Let $W[\,\cdot\,]$ denote the averaging with
this window. It is a linear filter that takes an image~$y$ and returns an image of the same
size,
\begin{equation}\label{eq:W}
  W[y](i) = \sum_k w_k\,y(i+k).
\end{equation}
Squares, products and ratios of images are taken pixel by pixel. The local mean and the
local variance of the image~$x$ are the images
\begin{align}
  \mu_x &= W[x], \label{eq:mu}\\
  \sigma_x^2 &= W[x^2]-\mu_x^2 . \label{eq:var}
\end{align}
The local mean $\mu_{\hat x}$ and the local variance $\sigma_{\hat x}^2$ of the decoded
image are defined in the same way, and the local covariance is
\begin{equation}\label{eq:cov}
  \sigma_{x\hat x} = W[x\hat x]-\mu_x\,\mu_{\hat x} .
\end{equation}
The SSIM value at the pixel~$i$ is the product of two factors:
\begin{align}
  \ssim_i(x,\hat x) &= \xi_1(i)\,\xi_2(i), \label{eq:ssim}\\
  \xi_1 &= \frac{2\mu_x\mu_{\hat x}+C_1}{\mu_x^2+\mu_{\hat x}^2+C_1}, \label{eq:xi1}\\
  \xi_2 &= \frac{2\sigma_{x\hat x}+C_2}{\sigma_x^2+\sigma_{\hat x}^2+C_2}. \label{eq:xi2}
\end{align}
The constants are $C_1=(K_1V_w)^2$ and $C_2=(K_2V_w)^2$, where~$V_w$ is the white pixel
value, $K_1=0.01$ and $K_2=0.03$. The factor~$\xi_1$ depends on the local means, which are
low-pass versions of the two images. The factor~$\xi_2$ depends on what remains in each
window after the removal of the local mean. We call them the low-pass factor and the
high-pass factor, after the two-band form of SSIM~\cite{reznik2023}. The
SSIM index of the two images is the mean of the values~\eqref{eq:ssim} over the~$N$ pixels
of the image:
\begin{equation}\label{eq:mssim}
  \ssim(x,\hat x) = \frac{1}{N}\sum_i \ssim_i(x,\hat x).
\end{equation}
In the following, the SSIM of an image is this mean. As the distortion measure we take
\begin{equation}\label{eq:loss}
  d(x,\hat x) = \sum_i\bigl(1-\ssim_i(x,\hat x)\bigr) ,
\end{equation}
which is the number $N\,(1-\ssim(x,\hat x))$. We call it the loss of SSIM, or the loss for
short. An encoder that minimizes the loss for its rate maximizes SSIM.

Let $e=\hat x-x$ denote the error image, and let~$\mu_e$ and~$\sigma_e^2$ denote its local
mean and its local variance, defined by formulas~\eqref{eq:mu} and~\eqref{eq:var} with the
image~$e$ in place of the image~$x$.

\begin{lemma}\label{lem:norm}
The following holds:
\begin{align}
  1-\xi_1 &= \frac{\mu_e^2}{\mu_x^2+\mu_{\hat x}^2+C_1}, \label{eq:l1}\\
  1-\xi_2 &= \frac{\sigma_e^2}{\sigma_x^2+\sigma_{\hat x}^2+C_2}. \label{eq:l2}
\end{align}
\end{lemma}
\begin{proof}
By formula~\eqref{eq:xi1}, the numerator of the quantity $1-\xi_1$ is
$\mu_x^2+\mu_{\hat x}^2-2\mu_x\mu_{\hat x}=\mu_e^2$. By formula~\eqref{eq:xi2}, the
numerator of the quantity $1-\xi_2$ is $\sigma_x^2+\sigma_{\hat x}^2-2\sigma_{x\hat x}$,
which is the local variance of the difference $\hat x-x$.
\end{proof}

The right-hand sides of formulas~\eqref{eq:l1} and~\eqref{eq:l2} are the squares of the
normalized metrics of Brunet, Vrscay and Wang~\cite{brunet2012}. Each factor of SSIM is thus one minus a squared error divided by the
square of a normalizer.

For small errors the denominators of formulas~\eqref{eq:l1} and~\eqref{eq:l2} can be
computed from the image~$x$ alone. We define the weight~$a$ of the low-pass factor and the
weight~$b$ of the high-pass factor as the images
\begin{align}
  a &= \frac{1}{2\mu_x^2+C_1}, \label{eq:a}\\
  b &= \frac{1}{2\sigma_x^2+C_2}. \label{eq:b}
\end{align}
Then, by Lemma~\ref{lem:norm},
\begin{equation}\label{eq:Dloss}
  d(x,\hat x) \approx \sum_i\Bigl[a(i)\,\mu_e^2(i)+b(i)\,\sigma_e^2(i)\Bigr].
\end{equation}
Approximation~\eqref{eq:Dloss} neglects the change of the denominators by the error and the
product of the losses of the two factors. The neglected terms are of the third and of the
fourth order in the error. The loss divides the square of the local mean of the
error by the number $2\mu_x^2+C_1$, and the local variance of the error by the number
$2\sigma_x^2+C_2$. The first divisor grows with the local mean of the image, and the second with its local variance.

The right-hand side of formula~\eqref{eq:Dloss} is a quadratic form of the error. We assume
that images are extended at their borders so that the matrix of the filter~$W$ is
symmetric, as with a symmetric extension that repeats the border sample. We use the letter~$W$ for this matrix as well. For an image~$y$, let $\diag(y)$ denote the diagonal
matrix with the elements of the image~$y$ on its diagonal.

\begin{lemma}\label{lem:G}
The following holds:
\begin{equation}\label{eq:quad}
  \sum_i\Bigl[a(i)\,\mu_e^2(i)+b(i)\,\sigma_e^2(i)\Bigr] = e^\T M\,e ,
\end{equation}
where
\begin{equation}\label{eq:G}
  M = \diag\bigl(W[b]\bigr)+W\,\diag(a-b)\,W .
\end{equation}
\end{lemma}
\begin{proof}
By formula~\eqref{eq:var} for the error image, $\sigma_e^2=W[e^2]-\mu_e^2$. The sum of the
products $b(i)\,W[e^2](i)$ over all pixels~$i$ is $\sum_j W[b](j)\,e(j)^2$, because the
matrix~$W$ is symmetric. Since $\mu_e=W[e]$, the sums of the products $a(i)\mu_e^2(i)$ and
$b(i)\mu_e^2(i)$ are $e^\T W\diag(a)We$ and $e^\T W\diag(b)We$.
\end{proof}

By formulas~\eqref{eq:Dloss} and~\eqref{eq:quad}, the matrix~\eqref{eq:G} is the
sensitivity matrix~\eqref{eq:Lquad} of SSIM. It depends on the image~$x$.

\emph{The assumptions.} The loss of SSIM meets assumptions a) to c). Every SSIM value is a
ratio of polynomials of the decoded image with a positive denominator. The loss therefore
has continuous derivatives of every order, and they are bounded for images with bounded
pixel values. Each of the two factors of an SSIM value lies between $-1$ and 1, so every
SSIM value is at most one, and by Lemma~\ref{lem:norm} it is one only when the error is
zero in the whole window. The loss is therefore not negative, and it is zero only when the
decoded image is the original image. The matrix~$M$ is positive definite, because the
weights~$a$ and~$b$ are positive, and an error that is not zero has a local mean or a
local variance that is not zero in some window. Its elements are continuous functions of
the image.

The first term of formula~\eqref{eq:G} is diagonal. It gives the pixel~$j$ the weight
\begin{equation}\label{eq:btilde}
  \tilde b(j) = W[b](j),
\end{equation}
which averages the weights $b(i)$ of all windows that contain the pixel~$j$. We call
the quantity
\begin{equation}\label{eq:r}
  r(j) = \tilde b(j)^{-1/2}
\end{equation}
the normalizer of the pixel~$j$. In flat areas, where $\sigma_x^2\ll C_2$, the normalizer
has its smallest value
\begin{equation}\label{eq:r0}
  r_0 = \sqrt{C_2} = K_2V_w .
\end{equation}
On edges and in texture the normalizer is close to $\sqrt2$ times the local standard
deviation. The second term of formula~\eqref{eq:G} acts on the local mean of the error
only. It replaces the weight~$b$ by the weight~$a$ for the part of the error that passes
the filter~$W$.

\subsection{The optimality condition for SSIM}\label{sec:noopt}

\begin{proposition}\label{prop:curv}
Let the window of SSIM have three or more pixels. No invertible map of images with
continuous derivatives of every order has a Jacobian matrix~$A^{-1}$ that satisfies
condition~\eqref{eq:cond}, with the matrix~$M$ of formula~\eqref{eq:G}, for all images of
an open set.
\end{proposition}

The proof is given in Appendix~\ref{app:curv}. Condition~\eqref{eq:cond} makes the
companding filter a map that preserves lengths, from the space of images with the squared
length $e^\T M\,e$ of a small step~$e$ to a Euclidean space. Such a map exists only if the
curvature tensor of the space of images is zero~\cite{lee2018}, and for SSIM
it is not zero. The cause is the high-pass factor. It divides the local variance of the
error, which is an energy of many pixels, by a number that grows with the local variance of
the image.

The compander of this paper is therefore not optimal, and its design is the search for a
pair of filters with a small penalty~\eqref{eq:penalty}. The compressors
of~\cite{linder1999} that act on single samples follow the mean sensitivity of a sample for
each of its values. For
SSIM the sensitivity of a pixel is the weight~\eqref{eq:btilde}, which depends on the
neighboring pixels and little on the value of the pixel. We therefore use filters that are
not of this kind.

\emph{Direct coding.} When the encoder codes the image itself, the matrix~$\Gamma$ of
formula~\eqref{eq:M} is the matrix~$M$. The penalty of direct coding is then dominated by
the spread of the pixel weights~\eqref{eq:btilde}. Let $\langle\cdot\rangle$ denote the mean
over the pixels of an image. We use the number
\begin{equation}\label{eq:dgain}
  \Delta_0 = \tfrac12\log_2\langle\tilde b\rangle-\tfrac12\langle\log_2\tilde b\rangle
\end{equation}
as the penalty of direct coding. It is the penalty~\eqref{eq:penalty} of one image for the first term of formula~\eqref{eq:G} alone. This is the rate that an encoder driven by squared
error gives away under SSIM, at high rates, when it codes an image directly. The penalty~$\Delta_0$ is zero when the local variance is the same everywhere, or far below the
constant~$C_2$ everywhere. It falls when the same scene is sampled more finely, because the
scene then has less variance inside the window. The second term of
formula~\eqref{eq:G} changes the weights of the lowest frequencies only. The compander treats
these frequencies as a separate band.

\section{The compander}\label{sec:filters}

\subsection{The high-pass band}\label{sec:space}

The high-pass factor compares what remains of two patches after the removal of their local
means. Consider the patch of the image~$x$ centered at a pixel~$i$. Let~$p$ denote the
vector with the elements
\begin{equation}\label{eq:p}
  p_k = x(i+k)-\mu_x(i),
\end{equation}
where the index~$k$ runs over the offsets of the window, and let
\begin{equation}\label{eq:norm}
  \nw{p}^2 = \sum_k w_k\,p_k^2
\end{equation}
denote the squared length of this vector with the weights of the window. The length
$\nw{p}$ is the local standard deviation $\sigma_x(i)$. We write~$\sigma$ for this number.
By formula~\eqref{eq:Dloss}, a small change~$dp$ of the vector~$p$ has the loss
\begin{equation}\label{eq:ds}
  ds^2 = \frac{\nw{dp}^2}{2\sigma^2+C_2}.
\end{equation}
Condition~\eqref{eq:cond} asks for a map of the vectors~$p$ whose output changes by a
vector of the squared length~$ds^2$ for every small change~$dp$.

Let $p=\sigma\vartheta$, where~$\vartheta$ is the direction of the vector~$p$, with
$\nw{\vartheta}=1$. A change of the direction~$\vartheta$ is a change of the shape of the
patch, and a change of the standard deviation~$\sigma$ is a change of its gain.

\emph{Division by the normalizer.} Formula~\eqref{eq:ds} suggests the vector
\begin{equation}\label{eq:u}
  u = \frac{p}{\sqrt{2\sigma^2+C_2}}.
\end{equation}
We call the divisor of formula~\eqref{eq:u} the normalizer of the patch. A change of shape
does not change the normalizer, so the squared length of the change of the vector~$u$ is
the loss~\eqref{eq:ds}, as condition~\eqref{eq:cond} requires. The length of a change of gain is not preserved. The length of the vector~$u$ is $\sigma/\sqrt{2\sigma^2+C_2}$, and a change
$d\sigma$ of the gain changes it by
\begin{equation}\label{eq:du}
  d\nw{u} = \frac{C_2}{2\sigma^2+C_2}\,\frac{d\sigma}{\sqrt{2\sigma^2+C_2}} ,
\end{equation}
where the second factor is the square root of the loss~\eqref{eq:ds} of this change. The
first factor tends to zero as the standard deviation~$\sigma$ grows. An encoder that codes
the vector~$u$ underrates the loss of an error of gain by the square of this factor, and
the inverse map amplifies such an error by the inverse of this factor. The decoder also
cannot recover the standard deviation~$\sigma$ from such a picture, because the squared
length $\nw{u}^2$ of the divided patch is close to $1/2$ for every large standard
deviation. The division by the normalizer is therefore not usable.

\emph{Division by a power of the normalizer.} Let
\begin{equation}\label{eq:nu}
  \nu = \sqrt{1+2\sigma^2/C_2}
\end{equation}
denote the normalizer $\sqrt{2\sigma^2+C_2}$ of the patch relative to its value~$r_0$ in
flat areas, and let~$\alpha$ denote an exponent between zero and one. Consider the vector
\begin{equation}\label{eq:uf}
  u_\alpha = \frac{p}{r_0\,\nu^{\alpha}} .
\end{equation}
The exponent $\alpha=1$ is the division by the normalizer, and the exponent $\alpha=0$ is a
constant scale, as in direct coding. Relative to the length~\eqref{eq:ds}, the
map~\eqref{eq:uf} stretches a change of shape by the factor $\nu^{1-\alpha}$ and a change
of gain by the factor $\nu^{1-\alpha}(1-\alpha\zeta)$, where
\begin{equation}\label{eq:zeta}
  \zeta = \frac{2\sigma^2}{2\sigma^2+C_2}
\end{equation}
is a number between zero and one. The matrix~$\Gamma$ of formula~\eqref{eq:M} then has two kinds
of eigenvalues, one for the directions of shape and one for the direction of gain:
\begin{align}
  \lambda_s &= \nu^{-2(1-\alpha)}, \label{eq:ls}\\
  \lambda_g &= \frac{\lambda_s}{(1-\alpha\,\zeta)^2}. \label{eq:lg}
\end{align}
Condition~\eqref{eq:cond} requires that both are equal to one constant for all patches. With
the exponent $\alpha=1$ the eigenvalue~$\lambda_s$ of shape is one for all patches, and the eigenvalue~$\lambda_g$ of
gain is~$\nu^4$, which has no bound. With an exponent $\alpha<1$ the eigenvalue of gain is
at most $(1-\alpha)^{-2}$ times the eigenvalue of shape, and the local variance of the
divided patch,
\begin{equation}\label{eq:S2patch}
  \nw{u_\alpha}^2 = \frac{\nu^2-1}{2\,\nu^{2\alpha}},
\end{equation}
grows with the standard deviation~$\sigma$ without bound. The decoder can then find the
number~$\nu$ from the local variance of the picture. The exponent trades one eigenvalue against the other.

\emph{The exponent.} For an image, the normalizer $r(j)$ of formula~\eqref{eq:r} takes the
place of the normalizer of one patch, so that the number~$\nu$ of the pixel~$j$ is the
ratio $r(j)/r_0$. The eigenvalues~\eqref{eq:ls} and~\eqref{eq:lg} become functions of the
pixel~$j$, with the number
\begin{equation}\label{eq:zetaj}
  \zeta(j) = \frac{2\,W[b^2\sigma_x^2](j)}{W[b](j)}
\end{equation}
in place of the number~\eqref{eq:zeta}. Every patch has one direction of gain. For an error
with uncorrelated elements of equal variance, the share of the energy that falls on this
direction is about
\begin{equation}\label{eq:rhow}
  \rho_w = \sum_k w_k^2 ,
\end{equation}
which is approximately $1/(4\pi\sigma_w^2)$ for a Gaussian window with the standard
deviation~$\sigma_w$. We estimate the penalty~\eqref{eq:penalty} of the division by the power by the number
\begin{equation}\label{eq:dalpha}
  \Delta(\alpha) = \tfrac12\log_2\bigl\langle(1-\rho_w)\lambda_s+\rho_w\lambda_g\bigr\rangle
   -\tfrac12\bigl\langle(1-\rho_w)\log_2\lambda_s+\rho_w\log_2\lambda_g\bigr\rangle .
\end{equation}
For the exponent $\alpha=0$ it is the penalty~\eqref{eq:dgain} of direct coding. The
difference $\Delta_0-\Delta(\alpha)$ is the rate that the division by the power saves at
high rates.

\begin{samepage}
\begin{proposition}\label{prop:alpha}
Let the numbers~$\zeta$ and~$\nu$ of every pixel be related as they are for one patch by
formulas~\eqref{eq:nu} and~\eqref{eq:zeta}:
\begin{equation}\label{eq:zetanu}
  \zeta = 1-\nu^{-2} .
\end{equation}
If the number~$\nu$ is not the same for all pixels, the following holds:
\begin{align}
  \left.\frac{d\Delta}{d\alpha}\right|_{\alpha=0} &< 0, \label{eq:slope0}\\
  \left.\frac{d\Delta}{d\alpha}\right|_{\alpha=1} &> 0. \label{eq:slope1}
\end{align}
\end{proposition}
\end{samepage}

\begin{figure}[t]
  \centering
  \includegraphics{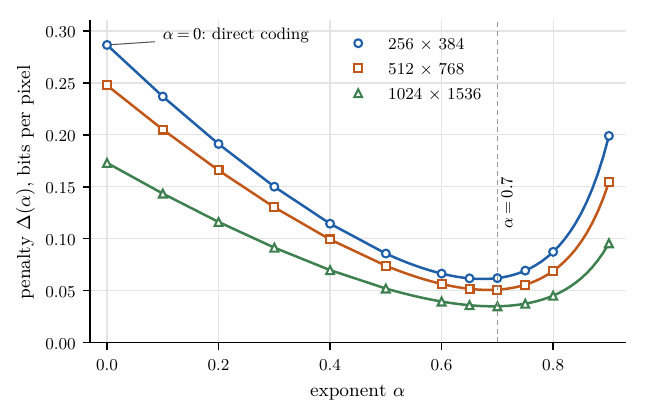}
  \caption{The penalty~\eqref{eq:dalpha} against the exponent~$\alpha$, as the mean over the 24 test images.}
  \label{fig:penalty}
\end{figure}

The proof is given in Appendix~\ref{app:alpha}. By Proposition~\ref{prop:alpha}, the best
exponent is strictly between zero and one for every image whose normalizer is not constant.
The value of the best exponent does not follow from a closed formula. It is the minimizer
of the function~\eqref{eq:dalpha}, and it depends on how the normalizer is distributed over
the image. Figure~\ref{fig:penalty} shows this function for the test images of this paper,
which are the 24 Kodak images~\cite{kodak} at three resolutions. Its minimum is flat.
For the mean over the test images, the penalty~\eqref{eq:dalpha} is lowest at the exponents 0.67, 0.68 and 0.69 at the three resolutions. For single images the best exponent is between 0.57 and 0.75. With the exponent 0.7 for all images, the penalty exceeds the penalty at the best exponent of each image by 0.002 bits per pixel on average, and by at most 0.022 bits per pixel. At the exponent one the mean penalty is 1.05, 0.84 and 0.46 bits per pixel, which is more than the penalty of direct coding at every resolution. The compander uses the exponent $\alpha=0.7$.

\subsection{The low-pass band}

The compander treats the local mean of the image separately. Let $W_L[\,\cdot\,]$ denote a
Gaussian low-pass filter with the standard deviation $\sigma_L=3$ pixels, which is the
filter of the two-band form of SSIM~\cite{reznik2023}. The low-pass band of
the image is the image $\mu=W_L[x]$, and its high-pass band is the image $x-\mu$. The low-pass band takes the place of the local mean~\eqref{eq:mu} in the low-pass factor.

By formulas~\eqref{eq:l1} and~\eqref{eq:a}, a small change $d\mu$ of the local mean has
the loss
\begin{equation}\label{eq:dsL}
  ds_L^2 = \frac{d\mu^2}{2\mu^2+C_1}
\end{equation}
in the low-pass factor. A map of the local mean preserves this length when its derivative
is $(2\mu^2+C_1)^{-1/2}$. Such a map is
\begin{equation}\label{eq:psi1}
  \psi_1(\mu) = \frac{1}{\sqrt2}\,\asinh\Bigl(\mu\sqrt{2/C_1}\Bigr).
\end{equation}
It is the optimal compressor of a distortion measure that acts on single
samples~\cite{linder1999}, here on the samples of the local mean. It is close to
linear below the pixel value
$\sqrt{C_1/2}$ and close to a logarithm above it.

The low-pass factor alone does not fix the map of the low-pass band. An error in the pass
band of the filter~$W_L$ is not constant inside the smaller window of SSIM, and the
high-pass factor counts a part of it. Let $\hat w(\omega)$ denote the frequency response of
the window. In a flat area, an error at the frequency~$\omega$ has the loss
$P_H(\omega)/C_2$ per unit of squared error in the high-pass factor, where
\begin{equation}\label{eq:PH}
  P_H(\omega) = 1-|\hat w(\omega)|^2 .
\end{equation}
We account for this part by a linear term:
\begin{equation}\label{eq:psi}
  \psi(\mu) = c_L\,\mu+\frac{1}{\sqrt2}\,\asinh\Bigl(\mu\sqrt{2/C_1}\Bigr),
\end{equation}
where
\begin{equation}\label{eq:cL}
  c_L = \sqrt{q_L}\,/\,r_0 .
\end{equation}
The number~$q_L$ stands for the response~\eqref{eq:PH} over the pass band of the filter~$W_L$. It is the weight of an error of the low-pass band relative to an error of the
high-pass band in a flat area. The compander uses the weight $q_L=0.1$. The
map~\eqref{eq:psi} gives fine steps to dark areas, where SSIM is most sensitive to the
local mean, and nearly uniform steps elsewhere.

\subsection{The reconstruction filter}

\begin{figure}[t]
  \centering
  \includegraphics{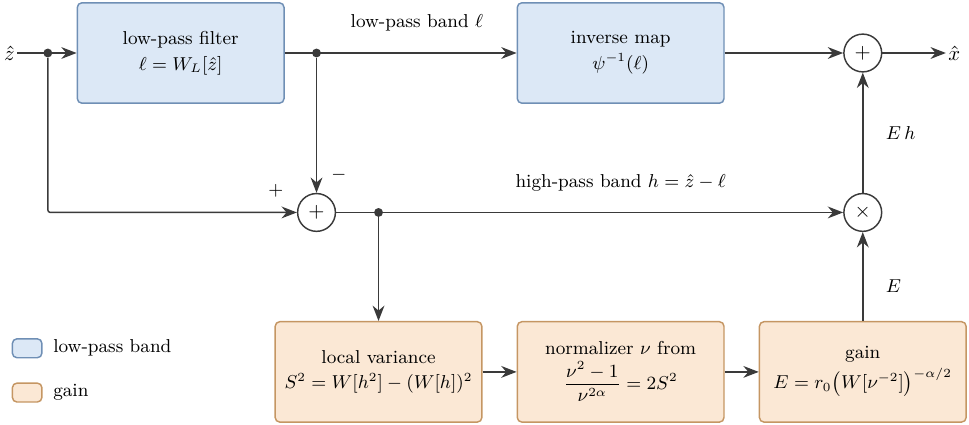}
  \caption{The reconstruction filter. All of its inputs come from the decoded picture.}
  \label{fig:post}
\end{figure}

The reconstruction filter is defined first, because the decoder side must work from the
decoded picture alone. Figure~\ref{fig:post} shows its operations. The filter splits the decoded
picture~$\hat z$ into its low-pass band~$\ell$ and its high-pass band~$h$,
\begin{align}
  \ell &= W_L[\hat z], \label{eq:ell}\\
  h &= \hat z-\ell . \label{eq:h}
\end{align}
It computes the local variance of the high-pass band with the window of SSIM,
\begin{equation}\label{eq:S}
  S^2 = W[h^2]-(W[h])^2 .
\end{equation}
By formula~\eqref{eq:S2patch}, the number $\nu\ge1$ of every pixel is the solution of the
equation
\begin{equation}\label{eq:nuS}
  \frac{\nu^2-1}{\nu^{2\alpha}} = 2S^2 .
\end{equation}
For every exponent $\alpha<1$ the left-hand side of equation~\eqref{eq:nuS} grows with the
number~$\nu$ from zero without bound, so the equation has exactly one solution. The filter
averages the weights~$\nu^{-2}$ as formula~\eqref{eq:btilde} does, and forms the gain:
\begin{align}
  \hat r &= r_0\,\bigl(W[\nu^{-2}]\bigr)^{-1/2}, \label{eq:rhat}\\
  E &= r_0\,(\hat r/r_0)^{\alpha}. \label{eq:E}
\end{align}
The decoded image is
\begin{equation}\label{eq:expander}
  \hat x = \psi^{-1}(\ell)+E\,h .
\end{equation}
The solution of equation~\eqref{eq:nuS}, the gain~\eqref{eq:E} and the inverse map~$\psi^{-1}$ are functions of one variable.

The gain multiplies the high-pass band only. An error of the gain by a small factor then
changes the image by this factor times the detail $E\,h$, and not by this factor times
the pixel value.

\subsection{The companding filter}\label{sec:pre}

\begin{figure}[t]
  \centering
  \setlength{\tabcolsep}{8pt}
  \begin{tabular}{@{}cc@{}}
  \includegraphics[width=0.40\textwidth]{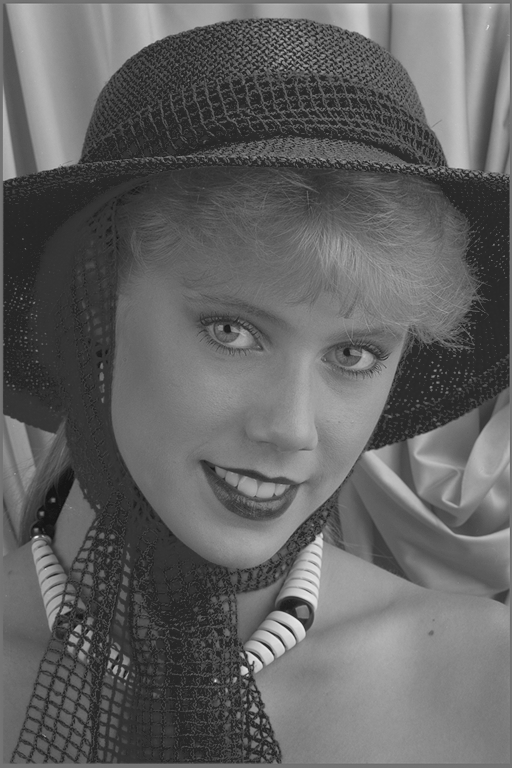} &
  \includegraphics[width=0.40\textwidth]{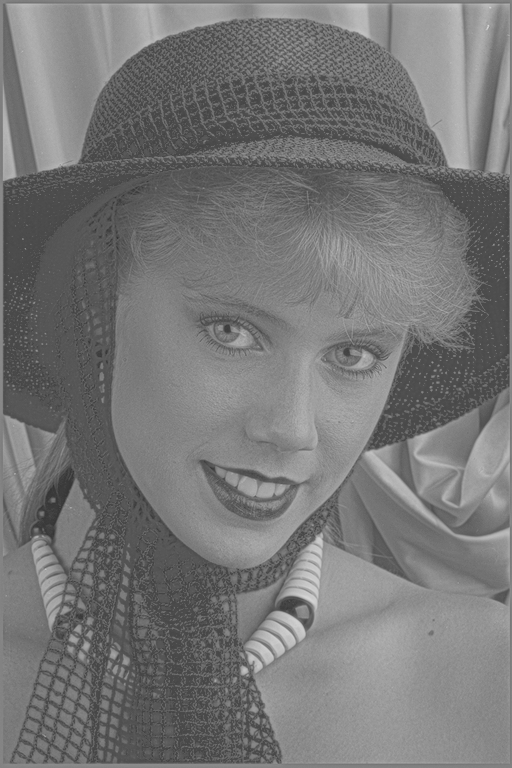} \\
  {\footnotesize image~$x$} & {\footnotesize picture $z=\Phi^{-1}(x)$}
  \end{tabular}
  \caption{The luma of test image 4 and its companded picture.}
  \label{fig:pic}
\end{figure}

The companding filter computes the inverse~\eqref{eq:phiinv} of the map~$\Phi$. For an image~$x$ it returns the picture~$z$ that solves the equation
\begin{equation}\label{eq:solve}
  \Phi(z) = x .
\end{equation}
Formulas~\eqref{eq:ell} to~\eqref{eq:expander} define the left-hand side of equation~\eqref{eq:solve} for every picture. They do not give the solution in closed form,
because the gain~\eqref{eq:E} depends on the picture, which is the unknown.

\emph{The structure of the solution.} An approximate solution follows from
formulas~\eqref{eq:r} and~\eqref{eq:expander}:
\begin{equation}\label{eq:z0}
  z \approx \psi(\mu)+\frac{x-\mu}{r_0\,(r/r_0)^{\alpha}},
\end{equation}
where $\mu=W_L[x]$ is the low-pass band of the image and~$r$ is its
normalizer~\eqref{eq:r}. The low-pass band is companded, and the high-pass band is divided
by a power of the normalizer. Figure~\ref{fig:pic} shows an example. The picture is the
image with lifted shadows and with less contrast on edges and in strong texture.
Formula~\eqref{eq:z0} is not exact, because the gain~\eqref{eq:E} that the reconstruction
filter computes from the picture differs slightly from the divisor in this formula.

\emph{The iteration.} The filter solves equation~\eqref{eq:solve} by iteration. It starts
from a picture~$z^{(0)}$. Let~$z^{(n)}$ denote the picture after~$n$ passes, and let
\begin{equation}\label{eq:iterr}
  e^{(n)} = \Phi(z^{(n)})-x
\end{equation}
denote the error of the image that the reconstruction filter makes of this picture. The
next picture is
\begin{equation}\label{eq:iter}
  z^{(n+1)} = z^{(n)}-\beta\,\frac{e^{(n)}}{g^{(n)}},
\end{equation}
where the number~$\beta$ is the step of the iteration, with $0<\beta\le1$, and the divisor
is
\begin{equation}\label{eq:g}
  g^{(n)} = \max\bigl(E,\,1/\psi'\bigr).
\end{equation}
In formula~\eqref{eq:g}, the gain~$E$ is the gain~\eqref{eq:E} for the picture~$z^{(n)}$,
and the derivative~$\psi'$ of the map~\eqref{eq:psi} is taken at the local mean
$\psi^{-1}(\ell)$ of the image. The two numbers are the slopes of the reconstruction
filter~\eqref{eq:expander} with respect to the high-pass band and to the low-pass band of
the picture. Iteration~\eqref{eq:iter} has the form of Newton's method for
equation~\eqref{eq:solve}. The Jacobian matrix~$A$ of the map~$\Phi$ is replaced by a
diagonal matrix with the larger of the two slopes at every pixel, and the correction is
multiplied by the step~$\beta$.

The iteration ends with the first pass in which the error~\eqref{eq:iterr} satisfies the
condition
\begin{equation}\label{eq:stop}
  \max_i\,\bigl|e^{(n)}(i)\bigr| \le \varepsilon .
\end{equation}
We call the number~$\varepsilon$ the tolerance of the companding filter. It is the
largest error of a pixel of the image, in pixel values, that the filter accepts. The
iteration also ends when the number of passes reaches a limit~$n_{\max}$. The step~$\beta$, the tolerance~$\varepsilon$ and the limit~$n_{\max}$ are parameters of the
companding filter. They can be changed without any change on the decoder side. A larger tolerance ends the iteration after fewer passes and
leaves a larger error of the inverse.

For a single patch with one gain the solution of equation~\eqref{eq:solve} exists and is
unique, because the left-hand side of equation~\eqref{eq:nuS} is monotone. We have no proof that
the iteration converges for every image.

\section{Implementation}\label{sec:impl}

The compander is implemented in C, and its source code is available as an open-source
package~\cite{ssimc}. This section gives a sketch of the implementation and its complexity.

\emph{The picture.} The picture is stored with the bit depth of the image. For 8-bit
images the constant~$r_0$ is 7.65, and the sample value of the picture is
\begin{equation}\label{eq:s}
  v = \mathrm{round}(16+14\,z).
\end{equation}
A flat area of the pixel value 0 then has the sample value 16, and a flat area of the pixel
value 255 has the sample value 219. The sample values below 16 and above 219 are margins.
They hold the overshoots of the picture at strong edges and the coding error.

\begin{figure}[t]
  \centering
  \includegraphics[width=\textwidth]{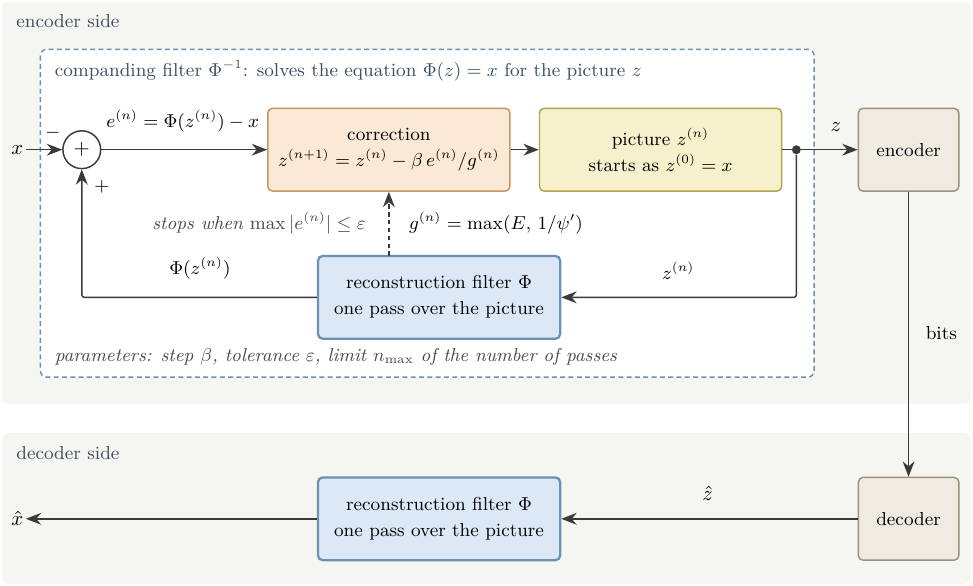}
  \caption{The implementation. The companding filter is a loop around the reconstruction filter.}
  \label{fig:impl}
\end{figure}

\emph{The two filters.} Figure~\ref{fig:impl} shows the implementation. The
reconstruction filter is one pass over the rows of the decoded picture, in which it
evaluates formulas~\eqref{eq:ell} to~\eqref{eq:expander}. The companding filter is a loop
around the same pass. It starts from the samples of the image as the picture~$z^{(0)}$.
Every pass applies the reconstruction filter to the current picture~$z^{(n)}$, compares
its output with the image~$x$, and corrects the picture by formula~\eqref{eq:iter}, with
the step $\beta=1/2$. The loop ends by condition~\eqref{eq:stop} with the tolerance~$\varepsilon$, or at the limit $n_{\max}=100$ of the number of passes, which was never
reached in the tests of this paper.

\emph{Complexity.} All pixel arithmetic is in 32-bit integers, so two implementations with
the same tables produce the same decoded image. The filters~$W$ and~$W_L$ have 11 and 21
taps with 10-bit coefficients, and the functions of one variable in
formulas~\eqref{eq:nuS},~\eqref{eq:E} and~\eqref{eq:expander} are look-up tables. One pass
costs 62 multiplications and four table look-ups per pixel. A pass of the companding filter
adds one division and two table look-ups per pixel for the correction~\eqref{eq:iter}. A
pixel of the decoded image depends on the decoded picture inside a square of
$41\times41$ pixels. The reconstruction filter can therefore follow the decoder with a
delay of 20 rows, and it can run on parts of a frame in parallel. Its memory is the picture
in 32-bit samples, 47 rows of work memory and the tables, which is 8.9~MB for a frame of
$1920\times1080$ pixels.

\begin{table}[t]
  \centering
  \caption{Complexity of the filters, as the mean over the 72 test inputs.}
  \label{tab:cpx}
  \small\setlength{\tabcolsep}{7pt}
  \begin{tabular}{@{}lccccc@{}}
    \toprule
     & \multicolumn{4}{c}{Companding filter with the tolerance~$\varepsilon$} & Reconstruction \\
    \cmidrule(lr){2-5}
     & $\varepsilon=1/16$ & $\varepsilon=1/4$ & $\varepsilon=1$ & $\varepsilon=4$ & filter \\
    \midrule
Passes over the picture,~$n$ & 21 & 15 & 11 & 8 & 1 \\
Multiplications per pixel, $62\,n$ & 1302 & 930 & 682 & 496 & 62 \\
Divisions per pixel,~$n$ & 21 & 15 & 11 & 8 & 0 \\
Table look-ups per pixel & 126 & 90 & 66 & 48 & 4 \\
Time per megapixel, s & 0.41 & 0.27 & 0.21 & 0.15 & 0.016 \\
Accuracy of the inverse, dB & 61.5 & 61.5 & 61.2 & 58.2 & -- \\
    \bottomrule
  \end{tabular}
\end{table}

Table~\ref{tab:cpx} gives the complexity for four values of the tolerance~$\varepsilon$. The test inputs are the 24 Kodak
images at the resolutions $256\times384$, $512\times768$ and
$1024\times1536$. The cost of the companding filter is proportional to the number of passes~$n$, and the tolerance sets this number. The accuracy of the inverse is the PSNR between the image~$x$ and the
image $\Phi(z)$ that the reconstruction filter makes of the 8-bit picture~$z$, without
coding. With the tolerance $\varepsilon=1/16$, which the tests of this paper use, the companding filter makes 17 to 25 passes, and the accuracy is 59.2, 60.9 and 64.3~dB at the three resolutions. The rounding of the picture to 8 bits limits this accuracy: the tolerance $\varepsilon=1/4$ gives the same accuracy within 0.01~dB in 30\% fewer passes. The times are measured on one thread of a 2.1~GHz processor.

For comparison, the neural post-processor of~\cite{hu2024}, designed for low complexity,
uses 516 multiply--accumulate operations per pixel, and the smallest networks
of~\cite{isik2023} have 57 thousand parameters. The cost of the present method
is on the encoder side.

\section{Tests}\label{sec:results}

\subsection{Test conditions}\label{sec:cond}

\emph{Images.} The test set is the 24 Kodak images~\cite{kodak} at three resolutions:
$256\times384$, $512\times768$ and $1024\times1536$ pixels. The three versions of an image
were decoded from its Photo CD file, which stores them as separate layers, with the same
color rendering. The file also holds a layer of $2048\times3072$ pixels. It is not used,
because under SSIM it behaves like the layer of $1024\times1536$ pixels after
interpolation. The decoded images are 8-bit sRGB images. They are converted to BT.709
YCbCr with 8 bits per sample, limited range, with luma values from 16 to 235, and 4:2:0
chroma.

\emph{Coded data.} The encoders code the luma plane alone, as a monochrome image, so that
rate and distortion refer to the same samples. With direct coding the encoder receives the luma
of the image, and with the compander it receives the companded picture of this luma. The
rate is the size of the bitstream in bits per pixel. The chroma planes are not coded,
except in the visual examples, which are coded in color.

\emph{Encoders.} The HEVC encoder~\cite{hevc} is x265, version 3.5, with one intra
picture, the preset slow, the tuning for PSNR, and adaptive quantization and psycho-visual
options off. It is run at a constant quantization parameter (QP), at ten values from 10 to 46. The VVC
encoder~\cite{vvc} is VVenC~\cite{vvenc}, version 1.15.0-dev (commit \texttt{529cef5}),
with one intra picture, the preset fast, and perceptual QP adaptation off, at the same
values of the QP. The JPEG~2000 encoder~\cite{jpeg2000} is OpenJPEG, version 2.5.4, with
the 9/7 wavelet and one quality layer, at twelve or thirteen target rates per resolution. All three are
run in configurations that optimize PSNR.

\emph{Compander.} The filters are those of the package~\cite{ssimc}, version 2.0, with the
exponent $\alpha=0.7$, the weight $q_L=0.1$, the step $\beta=1/2$ and the tolerance
$\varepsilon=1/16$. The same filters are used for all images, resolutions, encoders and
rates. The samples of the pictures lie between 48 and 226, so no sample is clipped.

\emph{Measures.} SSIM and PSNR compare the 8-bit decoded luma with the original luma,
after the reconstruction filter. SSIM is formula~\eqref{eq:mssim} with the standard
window and constants, over the windows inside the image. Let $R_{\mathrm c}(s)$ denote the
rate at which an image reaches the SSIM value~$s$ with the compander, and let
$R_{\mathrm d}(s)$ denote the rate at which it reaches this value with direct coding. Both
are obtained by monotone cubic interpolation of the logarithm of the rate against
$\ln(1-s)$ between the measured points. The rate change at equal SSIM over a range of SSIM
values is the number
\begin{equation}\label{eq:bd}
  \Delta R = \exp\Bigl(\,\overline{\ln R_{\mathrm c}(s)-\ln R_{\mathrm d}(s)}\,\Bigr)-1,
\end{equation}
where the bar denotes the mean over the values of $\ln(1-s)$ in the range. The main range
is SSIM from 0.92 to 0.996. Where a measured curve ends inside this range, the mean is taken over the part of the range that both curves cover. This occurs for one of the 216 combinations of image, resolution and encoder, and the covered part is at least 95\% of the range. For the comparison at equal rate, the SSIM and the
PSNR of each image at the given rate are obtained by the same interpolation, of
$\ln(1-\ssim)$ and of the PSNR against the logarithm of the rate. They are then averaged
over the images.

\subsection{Results}

\begin{figure}[t]
  \centering
  \includegraphics{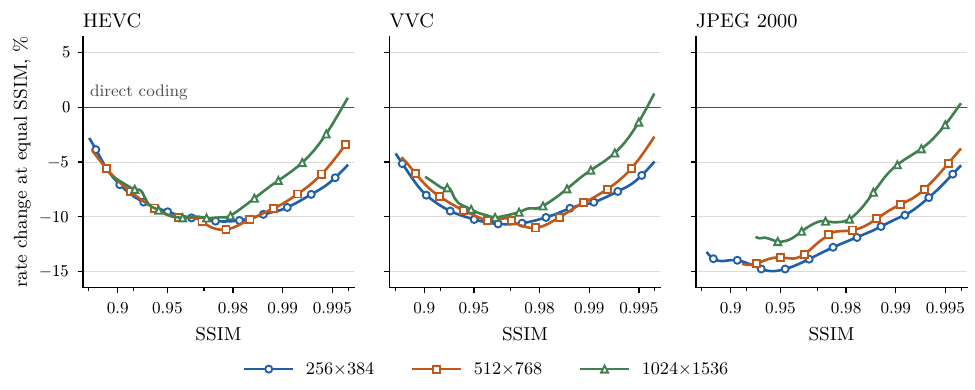}
  \caption{Rate change at equal SSIM relative to direct coding, as the mean over the 24 images.}
  \label{fig:gain}
\end{figure}

\begin{table}[t]
  \centering
  \caption{Rate change at equal SSIM relative to direct coding, in percent.}
  \label{tab:rate}
  \small\setlength{\tabcolsep}{7pt}
  \begin{tabular}{@{}llcccc@{}}
    \toprule
     & & \multicolumn{4}{c}{Range of SSIM values} \\
    \cmidrule(l){3-6}
     & & \multicolumn{2}{c}{0.92 to 0.996} & 0.92 to 0.98 & 0.98 to 0.996 \\
    \cmidrule(lr){3-4}\cmidrule(lr){5-5}\cmidrule(l){6-6}
    Encoder & Resolution & mean & range over the images & mean & mean \\
    \midrule
HEVC & $256\times 384$ & $-$9.1 & $-$13.8 to $-$4.0 & $-$9.7 & $-$8.6 \\
HEVC & $512\times 768$ & $-$8.9 & $-$14.3 to $-$4.4 & $-$10.0 & $-$7.9 \\
HEVC & $1024\times 1536$ & $-$7.3 & $-$13.5 to $-$3.6 & $-$9.6 & $-$5.4 \\
\addlinespace
VVC & $256\times 384$ & $-$9.1 & $-$14.5 to $-$3.5 & $-$10.2 & $-$8.2 \\
VVC & $512\times 768$ & $-$8.8 & $-$14.6 to $-$3.9 & $-$10.0 & $-$7.7 \\
VVC & $1024\times 1536$ & $-$7.0 & $-$13.8 to $-$3.4 & $-$9.2 & $-$5.0 \\
\addlinespace
JPEG 2000 & $256\times 384$ & $-$11.6 & $-$17.2 to $-$6.7 & $-$14.0 & $-$9.5 \\
JPEG 2000 & $512\times 768$ & $-$10.6 & $-$16.3 to $-$5.9 & $-$13.1 & $-$8.3 \\
JPEG 2000 & $1024\times 1536$ & $-$8.0 & $-$14.7 to $-$4.0 & $-$11.3 & $-$5.1 \\
    \bottomrule
  \end{tabular}
\end{table}

\begin{table}[t]
  \centering
  \caption{Average SSIM and PSNR of the luma at equal rate, with direct coding and with the compander.}
  \label{tab:eq}
  \small\setlength{\tabcolsep}{3.6pt}
  \begin{tabular}{@{}llcccccccc@{}}
    \toprule
     & & \multicolumn{4}{c}{0.5 bits per pixel} & \multicolumn{4}{c}{1 bit per pixel} \\
    \cmidrule(lr){3-6}\cmidrule(l){7-10}
     & & \multicolumn{2}{c}{SSIM} & \multicolumn{2}{c}{PSNR, dB} & \multicolumn{2}{c}{SSIM} & \multicolumn{2}{c}{PSNR, dB} \\
    \cmidrule(lr){3-4}\cmidrule(lr){5-6}\cmidrule(lr){7-8}\cmidrule(l){9-10}
    Encoder & Resolution & direct & compander & direct & compander & direct & compander & direct & compander \\
    \midrule
HEVC & $256\times 384$ & 0.8858 & 0.8897 & 33.73 & 32.44 & 0.9490 & 0.9553 & 38.31 & 37.04 \\
HEVC & $512\times 768$ & 0.9148 & 0.9200 & 36.36 & 35.24 & 0.9609 & 0.9661 & 40.65 & 39.50 \\
HEVC & $1024\times 1536$ & 0.9476 & 0.9520 & 40.06 & 39.28 & 0.9745 & 0.9779 & 43.73 & 42.90 \\
\addlinespace
VVC & $256\times 384$ & 0.8944 & 0.8995 & 34.18 & 32.97 & 0.9540 & 0.9604 & 38.82 & 37.59 \\
VVC & $512\times 768$ & 0.9219 & 0.9274 & 36.87 & 35.79 & 0.9650 & 0.9698 & 41.16 & 40.00 \\
VVC & $1024\times 1536$ & 0.9521 & 0.9562 & 40.56 & 39.78 & 0.9773 & 0.9801 & 44.24 & 43.33 \\
\addlinespace
JPEG 2000 & $256\times 384$ & 0.8518 & 0.8628 & 31.92 & 31.12 & 0.9292 & 0.9420 & 36.30 & 35.50 \\
JPEG 2000 & $512\times 768$ & 0.8900 & 0.9004 & 34.69 & 33.98 & 0.9471 & 0.9562 & 39.03 & 38.24 \\
JPEG 2000 & $1024\times 1536$ & 0.9348 & 0.9412 & 38.79 & 38.20 & 0.9674 & 0.9715 & 42.56 & 41.86 \\
    \bottomrule
  \end{tabular}
\end{table}

\emph{Rate at equal SSIM.} Table~\ref{tab:rate} gives the rate change~\eqref{eq:bd} over
the main range and over its two parts, as the mean over the 24 images, and
Figure~\ref{fig:gain} shows it at single SSIM values. With the HEVC encoder at
$512\times 768$, direct coding reaches the SSIM values 0.92 and 0.996 at mean rates of 0.50
and 2.8 bits per pixel. The compander reduces the rate for all 216 combinations of image,
resolution and encoder. The mean reduction over the main range is 9.1\% to 11.6\% at
$256\times384$, 8.8\% to 10.6\% at $512\times768$ and 7.0\% to 8.0\% at $1024\times1536$.
With the HEVC and VVC encoders the reduction is largest in the middle of the range and
falls toward both ends. At low rates the coding error removes local variance from the
decoded picture, and the gain that the reconstruction filter computes from this variance is
then too low. At high rates the bit depth of the picture limits the reduction.

\emph{Bit depth of the picture.} With the HEVC encoder at $1024\times 1536$ the compander
saves no rate above the SSIM value 0.996. A test at $512\times768$ shows that the cause is
the bit depth of the picture. In this test the picture is stored with 10 bits, as the
sample value $\mathrm{round}(64+56\,z)$, and coded with the 10-bit profile of the HEVC
encoder. Direct coding uses the same profile, with the samples of the image multiplied by
four. The mean rate change at equal SSIM is then $-$10.5\% over the main range, against
$-$8.9\% with the 8-bit picture, and $-$10.4\% over the SSIM values from 0.98 to 0.996,
against $-$7.9\%.

\emph{SSIM and PSNR at equal rate.} Table~\ref{tab:eq} gives the average SSIM and the
average PSNR of the luma at the rates of 0.5 and 1 bit per pixel. With the compander the
average SSIM is higher in all 18 cases of encoder, resolution and rate, and the average
PSNR is lower, by 0.6 to 1.3~dB. The loss of PSNR is expected. The encoder now minimizes
the squared error of the picture, and the reconstruction filter multiplies this error by
the gain, which is largest on edges and in strong texture, where SSIM tolerates errors
most.

\begin{figure}[t]
  \centering
  \setlength{\tabcolsep}{3pt}
  \newcommand{\lab}[1]{\footnotesize\begin{tabular}[t]{@{}c@{}}#1\end{tabular}}
  \begin{tabular}{@{}ccc@{}}
  \includegraphics[width=0.325\textwidth]{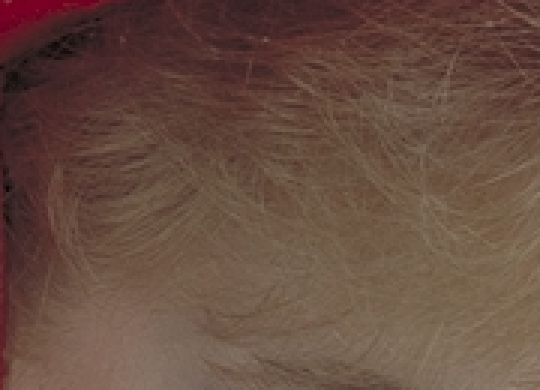} &
  \includegraphics[width=0.325\textwidth]{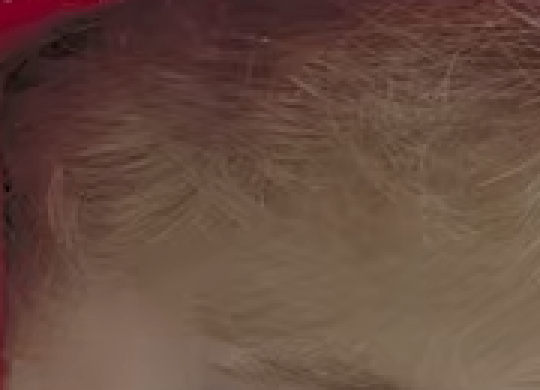} &
  \includegraphics[width=0.325\textwidth]{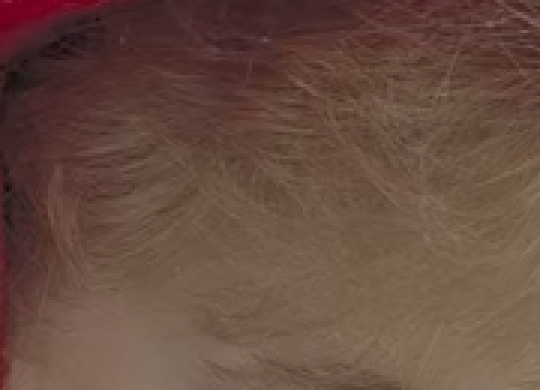} \\
  \lab{original\\ image 4} & \lab{direct coding, 1.000 bpp\\ SSIM 0.959, PSNR 40.3 dB} & \lab{with the compander, 0.997 bpp\\ SSIM 0.967, PSNR 39.2 dB} \\[18pt]
  \includegraphics[width=0.325\textwidth]{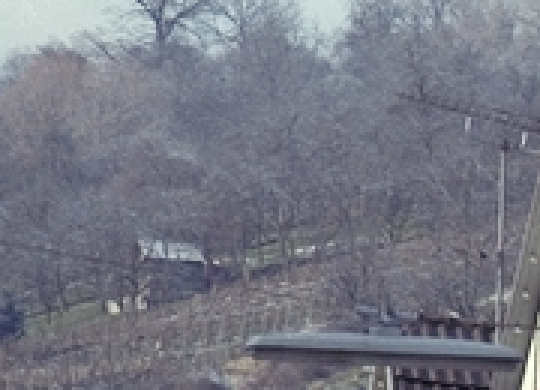} &
  \includegraphics[width=0.325\textwidth]{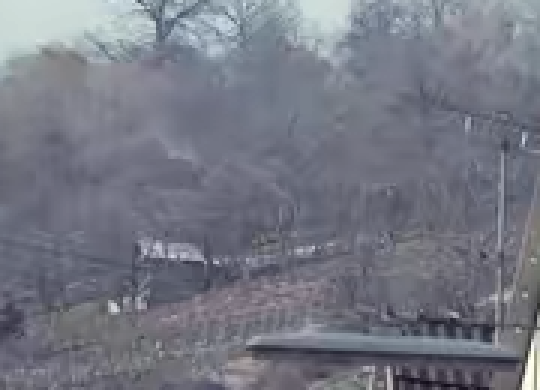} &
  \includegraphics[width=0.325\textwidth]{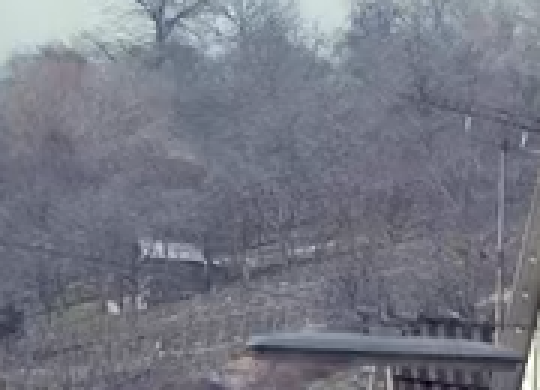} \\
  \lab{original\\ image 8} & \lab{direct coding, 0.997 bpp\\ SSIM 0.949, PSNR 35.5 dB} & \lab{with the compander, 0.996 bpp\\ SSIM 0.958, PSNR 33.5 dB} \\[18pt]
  \includegraphics[width=0.325\textwidth]{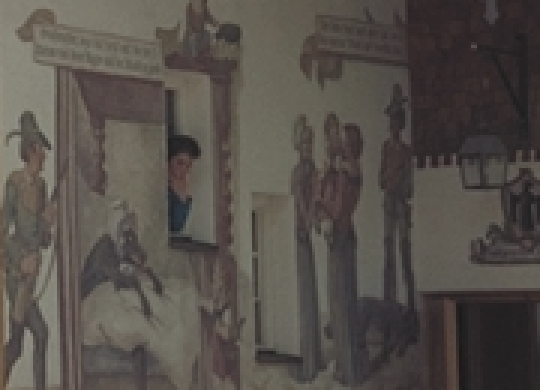} &
  \includegraphics[width=0.325\textwidth]{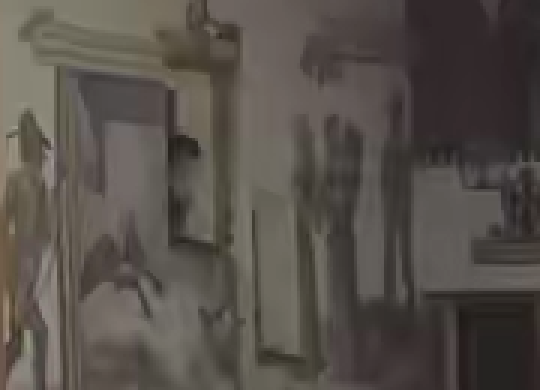} &
  \includegraphics[width=0.325\textwidth]{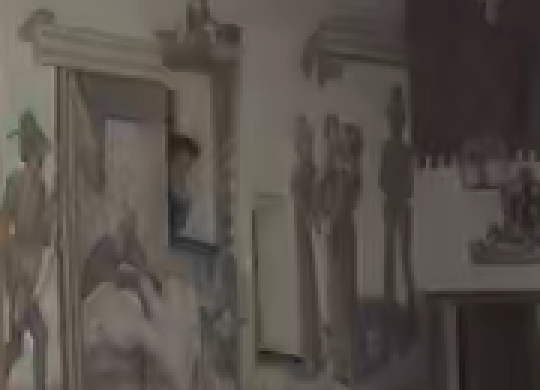} \\
  \lab{original\\ image 24} & \lab{direct coding, 0.499 bpp\\ SSIM 0.890, PSNR 32.7 dB} & \lab{with the compander, 0.499 bpp\\ SSIM 0.900, PSNR 31.2 dB}
  \end{tabular}
  \caption{Details of three images at $512\times768$, coded with HEVC at equal rate and enlarged three times. Rates are in bits per pixel (bpp).}
  \label{fig:vis}
\end{figure}

\emph{Visual examples.} The author inspected the 24 test images at $512\times768$, coded
in color by the HEVC encoder at equal rates of 0.5 bits per pixel, with direct coding and
with the compander. The images are coded in the 4:2:0 format, with the compander applied
to the luma and with the chroma planes unchanged, and the rates include the chroma. With
the compander the images looked similar to the images of direct coding or better. The
improvements were in fine spatial detail.

Figure~\ref{fig:vis} shows three examples, at rates at which the differences are clearly
visible. Direct coding removes strands of hair in image~4 and detail of the trees in the
background of image~8. In image~24 it blurs the figures of the mural and the person in the
window. With the compander these details remain visible.

\emph{Dependence on the encoder.} The three encoders differ in their transforms, prediction
and lossless coding, but their mean rate changes differ by at most 2.5 percentage points at
every resolution. Over the 72 combinations of image and resolution, the correlation between
the rate changes of any two encoders is 0.87 or more. This agrees with
formula~\eqref{eq:RD}, in which the penalty~$\Delta$ depends on the image and on the
filters, and not on the encoder. The savings of the compander therefore add to those of a
better codec.

\emph{Dependence on the image.} By formula~\eqref{eq:RD}, the compander saves the rate
$\Delta_0-\Delta(\alpha)$ at high rates, where~$\Delta_0$ is the
penalty~\eqref{eq:dgain} of direct coding and $\Delta(\alpha)$ is the
penalty~\eqref{eq:dalpha} of the compander. Both numbers are computed from the image alone.
For the test images the mean penalty of direct coding is 0.29, 0.25 and 0.17 bits per pixel
at the three resolutions. The compander is predicted to save about four fifths of it, which
is 0.22, 0.20 and 0.14 bits per pixel. With the HEVC encoder the measured savings at the
SSIM value 0.99 are 0.19, 0.18 and 0.11 bits per pixel. Over the 72 combinations of image
and resolution, the correlation between the predicted and the measured savings is 0.86 at
this SSIM value and 0.63 at the SSIM value 0.98. The reduction falls with the resolution
because the penalty of direct coding does.

\emph{The tolerance.} The tests above use the tolerance $\varepsilon=1/16$. With the
tolerance $\varepsilon=4$ the companding filter makes 8 passes on average at
$512\times 768$, in place of 22, and the mean rate change of the HEVC encoder is
$-$8.3\%, against $-$8.9\%.

\section{Discussion}\label{sec:disc}

\emph{Extensions.} MS-SSIM~\cite{msssim2003} and the multi-band form of
SSIM~\cite{reznik2027} multiply high-pass factors of the form~\eqref{eq:xi2}
for several scales or sub-bands. For small errors their loss is a sum of terms of the
form~\eqref{eq:Dloss}, one for every scale or sub-band. The same design then gives every
band its own normalizer and its own gain, computed by formulas~\eqref{eq:S}
to~\eqref{eq:E} from that band of the decoded picture. For content of high dynamic range,
the constants of SSIM can be made functions of the local mean pixel value and of the
transfer characteristic of the display~\cite{reznik2026}. The reconstruction filter has
the local mean in its low-pass band, so it can compute these constants.

\emph{A known coding error.} The coding error removes a part of the local
variance~\eqref{eq:S} of the decoded picture, and the gain of the reconstruction filter is
then too low. The decoder side knows the size of the error approximately from the QP of
the codec. The reconstruction filter can add the mean squared error for this QP, taken from a table, to the local variance~\eqref{eq:S}. In a test with the HEVC and VVC encoders, this correction increases the reduction of the rate at equal SSIM by 0.9 to 1.5 percentage points over the main range. Over the SSIM values from 0.80 to 0.92 at $512\times 768$, the reduction grows from 5\% to 12\%. This
design may be appealing for practical systems in which the QP is readily available on the
decoder side.

\emph{Limits.} The theory holds for high rates, and for a codec whose gap to the
theoretical rate is the same for the image and for the companded picture. With the HEVC and VVC encoders at $512\times 768$ the compander saves no rate below the SSIM value of about 0.8. The
compander follows SSIM, and other metrics can disagree. The tests cover still images and
intra coding. For video the filters are applied to every frame. A check used six sequences made from test images by a constant motion and added noise. The mean reduction of the rate of the HEVC encoder at equal SSIM, over the values from 0.92 to 0.98, is 10.3\% with prediction between frames and 7.5\% with intra coding of the same sequences. Prediction between
frames does not reduce the saving in this check.

\section{Conclusions}

The design of a compander for a distortion measure other than squared error is a known
problem of quantization theory. This paper reduced it to practice for image coding, with
the SSIM index as the distortion measure and with standard codecs optimized for PSNR as the
quantizers. SSIM meets the assumptions of the theory. The theory gives a lower bound on the
rate of any compander, and no compander for SSIM reaches it. Consequently, the proposed
compander is a nearly optimal design. By the theory, its redundancy over the lower bound is
about one fifth of that of direct coding.

The compander is a pair of fixed filters around the codec. The reconstruction filter,
after the decoder, splits the decoded picture into a low-pass band and a high-pass band. It
applies a fixed nonlinear map to the low-pass band, and it multiplies the high-pass band by
a gain computed from the local variance of this band. The companding filter, before the
encoder, is the inverse of the reconstruction filter, computed by iteration. The compander
needs no training, no side information and no changes to the codec.

With HEVC, VVC and JPEG~2000 encoders on the 24 Kodak images at three resolutions, the
compander reduces the rate at equal SSIM by about 10\%, 9\% and 7\%, from the lowest to the highest
resolution. The reduction is similar for all encoders, and it follows the saving that the
theory predicts from the image. At equal rate the compander preserves fine detail that
direct coding removes, such as strands of hair, while the average PSNR falls by
0.6 to 1.3~dB. The open-source implementation uses integer arithmetic. The reconstruction
filter costs 62 multiplications per pixel, and the companding filter repeats this
computation 8 to 21 times. The design extends to MS-SSIM, to the multi-band form of
SSIM and to SSIM for content of high dynamic range.

\appendix

\section{Proof of Proposition~\ref{prop:curv}}\label{app:curv}

Suppose that such a map exists on an open set of images. By condition~\eqref{eq:cond}, its
Jacobian matrix~$A^{-1}$ satisfies
\begin{equation}\label{eq:pfJ}
  \bigl(A^{-1}\bigr)^\T A^{-1} = M(x)/c .
\end{equation}
The map then takes the images of this set, among which a small step~$e$ has the squared
length $e^\T M(x)\,e/c$, into a Euclidean space, and it preserves all lengths. This is
possible only if the curvature tensor of the space of images with this length is zero at
every image of the set~\cite[Theorem~7.10]{lee2018}. The components of the curvature tensor
are ratios of polynomials of the pixel values, with denominators that are not zero for any
image. If they are zero on an open set of images, they are zero for all images. It is
therefore enough to show that the tensor is not zero at one image. We take the image whose
pixel values are all zero, and we call it the zero image.

Let~$w_i$ denote the vector of the weights with which the pixels of the image enter the
window of the pixel~$i$, so that the local mean is $\mu_x(i)=w_i^\T x$. Let
\begin{equation}\label{eq:pfB}
  B_i = \diag(w_i)-w_iw_i^\T .
\end{equation}
The local variance~\eqref{eq:var} at the pixel~$i$ is the quadratic form $x^\T B_i\,x$, and
formula~\eqref{eq:G} is
\begin{equation}\label{eq:pfGsum}
  M(x) = \sum_i\Bigl[a(i)\,w_iw_i^\T+b(i)\,B_i\Bigr] .
\end{equation}
The weights $a(i)$ and $b(i)$ of formulas~\eqref{eq:a} and~\eqref{eq:b} depend on the image
through the quadratic forms $(w_i^\T x)^2$ and $x^\T B_i\,x$. At the zero image their first
derivatives with respect to the pixel values are zero, and their second derivatives with
respect to the pixel values $x(j)$ and $x(l)$ are
\begin{align}
  \frac{\partial^2 a(i)}{\partial x(j)\,\partial x(l)} &= -\frac{4}{C_1^2}\,w_i(j)\,w_i(l), \label{eq:pfa2}\\
  \frac{\partial^2 b(i)}{\partial x(j)\,\partial x(l)} &= -\frac{4}{C_2^2}\,B_i(j,l). \label{eq:pfb2}
\end{align}
The first derivatives of the matrix~$M$ are then zero at the zero image. At such a point
the Christoffel symbols are zero, and their derivatives contain the second derivatives of the matrix~$M$ only. By the coordinate formula of the
curvature tensor~\cite[formula (7.8)]{lee2018}, the component of this tensor with the
indices~$j$,~$l$,~$l$ and~$j$ is then the number
\begin{equation}\label{eq:pfK}
  K_{jl} = \frac{\partial^2 M(j,l)}{\partial x(j)\,\partial x(l)}
     -\frac12\,\frac{\partial^2 M(l,l)}{\partial x(j)^2}-\frac12\,\frac{\partial^2 M(j,j)}{\partial x(l)^2} .
\end{equation}
The substitution of formulas~\eqref{eq:pfGsum},~\eqref{eq:pfa2} and~\eqref{eq:pfb2} into
formula~\eqref{eq:pfK} gives
\begin{equation}\label{eq:pfKsum}
  K_{jl} = \frac{4}{C_2^2}\sum_i\Bigl[B_i(j,j)\,B_i(l,l)-B_i(j,l)^2\Bigr] .
\end{equation}
The terms of the weights $a(i)$ cancel, because the matrices $w_iw_i^\T$ have rank one.
By formula~\eqref{eq:pfB}, for two different pixels~$j$ and~$l$ the bracket of
formula~\eqref{eq:pfKsum} is
\begin{equation}\label{eq:pfminor}
  B_i(j,j)\,B_i(l,l)-B_i(j,l)^2 = w_i(j)\,w_i(l)\,\bigl(1-w_i(j)-w_i(l)\bigr) .
\end{equation}
The weights of a window are positive, and their sum is one. For a window of three or more
pixels the number~\eqref{eq:pfminor} is therefore positive when the pixels~$j$ and~$l$ both
lie in the window of the pixel~$i$, and it is zero otherwise. The number~$K_{jl}$ is then
positive for every two pixels that share a window, and the curvature tensor is not zero at
the zero image. The constant~$c$ of formula~\eqref{eq:pfJ} scales the tensor and does not
make it zero.

\section{Proof of Proposition~\ref{prop:alpha}}\label{app:alpha}

Let~$m$ denote the function
\begin{equation}\label{eq:pfm}
  m = (1-\rho_w)+\rho_w\,(1-\alpha\zeta)^{-2}
\end{equation}
of the pixel, and let~$\ln$ denote the natural logarithm. By formulas~\eqref{eq:ls}
and~\eqref{eq:lg}, formula~\eqref{eq:dalpha} is
\begin{equation}\label{eq:pfDelta}
  \Delta(\alpha)\,\ln2 = \tfrac12\ln\bigl\langle\nu^{-2(1-\alpha)}\,m\bigr\rangle
    +(1-\alpha)\,\langle\ln\nu\rangle+\rho_w\,\bigl\langle\ln(1-\alpha\zeta)\bigr\rangle .
\end{equation}
The derivative with respect to the exponent is
\begin{equation}\label{eq:pfder}
  \frac{d\Delta}{d\alpha}\,\ln2 =
  \frac{\bigl\langle\nu^{-2(1-\alpha)}\bigl[m\ln\nu+\rho_w\,\zeta\,(1-\alpha\zeta)^{-3}\bigr]\bigr\rangle}
       {\bigl\langle\nu^{-2(1-\alpha)}\,m\bigr\rangle}
  -\langle\ln\nu\rangle-\rho_w\Bigl\langle\frac{\zeta}{1-\alpha\zeta}\Bigr\rangle .
\end{equation}
Suppose that the number~$\nu$ is not the same for all pixels. By Chebyshev's sum inequality, the mean of the product of two increasing functions of the number~$\nu$ is then larger than the product of their means. The mean of the product of an increasing and a decreasing function is smaller than the product of their means.

At the exponent $\alpha=0$ the function~$m$ is one, and formula~\eqref{eq:pfder} is
\begin{equation}\label{eq:pf0}
  \frac{d\Delta}{d\alpha}\,\ln2 =
  \Bigl[\frac{\langle\nu^{-2}\ln\nu\rangle}{\langle\nu^{-2}\rangle}-\langle\ln\nu\rangle\Bigr]
  +\rho_w\Bigl[\frac{\langle\nu^{-2}\,\zeta\rangle}{\langle\nu^{-2}\rangle}-\langle\zeta\rangle\Bigr].
\end{equation}
The functions $\ln\nu$ and~$\zeta$ increase with the number~$\nu$, and the function~$\nu^{-2}$ decreases. Both brackets of formula~\eqref{eq:pf0} are therefore negative.

At the exponent $\alpha=1$, let $t=\nu^2$. By formula~\eqref{eq:zetanu}, the function~$m$
is then $(1-\rho_w)+\rho_w t^2$, and formula~\eqref{eq:pfder} is
\begin{equation}\label{eq:pf1}
  \frac{d\Delta}{d\alpha}\,\ln2 =
  \Bigl[\frac{\langle m\ln\nu\rangle}{\langle m\rangle}-\langle\ln\nu\rangle\Bigr]
  +\rho_w\Bigl[\frac{\langle(t-1)\,t^2\rangle}{\langle m\rangle}-\langle t-1\rangle\Bigr].
\end{equation}
The functions~$m$ and $\ln\nu$ increase with the number~$\nu$, so the first bracket is
positive. For the second bracket, the same inequality gives
\begin{equation}\label{eq:pfc1}
  \bigl\langle(t-1)\,t^2\bigr\rangle \ge \langle t-1\rangle\,\langle t^2\rangle ,
\end{equation}
and, since the number~$t$ is at least one,
\begin{equation}\label{eq:pfc2}
  t^2-m = (1-\rho_w)\,(t^2-1) \ge 0 .
\end{equation}
The mean $\langle t^2\rangle$ is therefore at least the mean $\langle m\rangle$, and the
second bracket is not negative.

\end{document}